\RequirePackage{fix-cm}
\documentclass[twocolumn,epjc3]{svjour3}
\smartqed
\RequirePackage{graphicx}
\RequirePackage{amsmath,amssymb}
\RequirePackage{booktabs}
\RequirePackage{xcolor}
\RequirePackage[numbers,sort&compress]{natbib}
\RequirePackage[colorlinks,citecolor=blue,urlcolor=blue,linkcolor=blue]{hyperref}

\newcommand{\GeV}{\,\mathrm{GeV}}
\newcommand{\MeV}{\,\mathrm{MeV}}
\newcommand{\keV}{\,\mathrm{keV}}
\newcommand{\fm}{\,\mathrm{fm}}

\newcommand{\bb}{b\bar b}
\newcommand{\stth}{\sigma_{\rm th}}

\begin{document}

\title{Physics-informed calibration of heavy-quarkonium potentials and a matched classical--quantum neural benchmark for the radial Schr\"odinger problem}

\author{Tariq Mahmood\thanksref{e1,addr1}
        \and
        Alfredo Raya\thanksref{e2,addr2,addr3}
        \and
        HassabAlla M.A. Mahmoud\thanksref{e3,addr4}
        \and
        Aftab Ahmad\thanksref{e4,addr5}
}

\thankstext{e1}{e-mail: tariqmahmood.chep@pu.edu.pk}
\thankstext{e2}{e-mail: alfredo.raya@umich.mx}
\thankstext{e3}{e-mail: hmahmoud@kku.edu.sa}
\thankstext{e4}{e-mail: aftabahmad@gu.edu.pl}
\institute{Centre for High Energy Physics, University of the Punjab, Lahore, Pakistan \label{addr1}
           \and
           Facultad de Ingenier\'ia El\'ectrica, Universidad Michoacana de San Nicol\'as de Hidalgo, 58040 Morelia, Michoac\'an, Mexico \label{addr2}
           \and
           Centro de Ciencias Exactas, Universidad del B\'io-B\'io, Casilla 447, Chill\'an, Chile \label{addr3}
           \and
           Department of Physics, College of Science, King Khalid University, Abha 61413, Saudi Arabia.\label{addr4}
           \and
           Institute of Physics, Gomal University, 29220 D.~I.~Khan, KPK, Pakistan. \label{addr5}
}

\maketitle

\begin{abstract}
We calibrate three central quark--antiquark potentials and a Breit--Fermi spin-dependent extension against the charmonium and bottomonium levels that lie below the open-flavor thresholds, using a differentiable finite-difference eigensolver whose parameter gradients follow from the Hellmann--Feynman theorem. Instead of matching three levels with three parameters, we fit nine spin-averaged levels jointly, determine the theory uncertainty from the condition $\chi^2/\mathrm{dof}=1$ and measure predictivity with leave-one-out cross-validation. A Cornell potential with flavor-dependent parameters requires a theory uncertainty of $8.4\MeV$; a flavor-universal potential with a one-loop running coupling frozen at $\alpha_{\rm eff}\simeq0.60$ requires $10.1\MeV$ with one parameter fewer, and explains why the effective Coulomb strength fitted separately to charmonium exceeds that of bottomonium. A universal Cornell potential needs $13.5\MeV$. The spin-dependent model describes 8 charmonium and 14 bottomonium states with residuals of about $6\MeV$. Observables excluded from every fit discriminate between models: the ratio $\Gamma_{ee}(2S)/\Gamma_{ee}(1S)$ of charmonium is reproduced within 1\% by the running-coupling potential, bottomonium E1 widths with $J=1,2$ agree with experiment while the two $J=0$ widths come out too large, and the $\psi(2S)\to\gamma\chi_{cJ}$ widths are overestimated by factors of 1.2 to 2.2. On the same Hamiltonians we compare, without any supervision by reference solutions, a classical physics-informed neural network with a four-qubit parameterized quantum circuit with data re-uploading, trained by the variational principle for the $1S$, $2S$ and $1P$ states with five random seeds each. Both reach energy errors of about $10\keV$ for the ground states; the circuit, with twenty times fewer parameters, is more robust for the $2S$ state and less accurate in the tail of the $1P$ state. Finally, we show why a potential calibrated on charmonium and bottomonium gives an unreliable description of the top-pair threshold.
\end{abstract}

\section{Introduction}
\label{sec:intro}

Heavy quarkonium has been a testing ground for the strong interaction since the first charmonium states were found. The large quark mass makes the relative motion slow enough for a Schr\"odinger description, and a static potential that interpolates between one-gluon exchange at short distance and a linear confining term at long distance reproduces the low-lying spectrum with a handful of parameters~\cite{Eichten:1978tg,Eichten:1979ms,Godfrey:1985xj,Lucha:1991vn}. Effective field theories have since placed this picture on firm ground~\cite{Brambilla:2004jw,Brambilla:2010cs}, and lattice QCD computes the static energy directly~\cite{Bali:2000gf,Asmussen:2025}. Potential models remain in wide use because they give wavefunctions, decay rates and transition amplitudes from a single Hamiltonian~\cite{Barnes:2005pb,Ebert:2011jc,Li:2009zu}.

Calibrating such a model is an inverse problem. The parameters are inferred from masses, and the quality of the inference depends on how many independent levels enter, how their uncertainties are assigned and whether the model is tested on observables it was not fitted to. A common shortcut fixes three parameters per flavor with three levels per flavor. The fit is then exact by construction, leaves no degrees of freedom to estimate a model uncertainty and says nothing about predictivity. Levels above the open-flavor thresholds are sometimes used as validation, although their masses are shifted by coupling to meson pairs that a single-channel potential does not contain~\cite{Barnes:2005pb,Li:2009zu}.

Machine-learning methods have entered this field from two directions. Neural networks have been used as trial functions for the Schr\"odinger equation with Cornell-type potentials~\cite{Mutuk:2019,Mahmood:2024}, following the idea of Lagaris and co-workers~\cite{Lagaris:1998} that was later formalized as physics-informed neural networks (PINNs)~\cite{Raissi:2019} and extended to unsupervised eigenvalue problems~\cite{Jin:2022}. In parallel, deep networks have been trained to reconstruct heavy-quark potentials and flux tubes from lattice data~\cite{Shi:2021qri,Kou:2025} and holographic models of quarkonium~\cite{Zhang:2026}. Parameterized quantum circuits offer a different class of trial functions~\cite{Mitarai:2018,PerezSalinas:2020,Schuld:2021}, and differentiable circuits have been used to solve differential equations~\cite{Kyriienko:2021}. We recently compared classical and quantum physics-informed networks on one-dimensional textbook potentials~\cite{Mahmood:2026}. What is missing is a comparison on a problem with physical content, run without supervision by the exact answer and with enough repetitions to tell genuine differences from training noise.

This work addresses both points. Section~\ref{sec:models} defines the potentials. Section~\ref{sec:inverse} sets up a joint calibration with a data-driven theory uncertainty and cross-validation, using all levels below threshold. Section~\ref{sec:spectra} presents the spectra and Sect.~\ref{sec:observables} tests the models on electronic widths and electric-dipole transitions that never enter the fits. Section~\ref{sec:neural} compares the classical and quantum surrogates. Section~\ref{sec:top} explains why the calibrated potentials say little about the top-pair threshold, where an excess consistent with quasi-bound toponium was recently observed~\cite{CMS:2025kzt,ATLAS:2026,CMS:2026lj}. Section~\ref{sec:conclusions} states what we conclude.

\section{Potential models}
\label{sec:models}

\subsection{Radial problem}

For equal constituent masses $m_Q$ the reduced radial function $u_{n\ell}(r)=rR_{n\ell}(r)$ obeys
\begin{equation}
-\frac{1}{m_Q}u''_{n\ell}+\left[\frac{\ell(\ell+1)}{m_Qr^2}+V(r)\right]u_{n\ell}=E_{n\ell}u_{n\ell},
\label{eq:schr}
\end{equation}
with $u(0)=u(r_{\max})=0$ and $\int_0^{r_{\max}}u^2\,dr=1$, in units $\hbar=c=1$. The meson mass is $M_{n\ell}=2m_Q+E_{n\ell}$. We fix $m_c=1.50\GeV$ and $m_b=4.80\GeV$; the additive constant of the potential absorbs the remaining freedom, since $2m_Q$ and a constant shift of $V$ cannot be separated by masses alone. Eq.~(\ref{eq:schr}) is discretized with a three-point second derivative on $N=3000$ interior nodes with $r_{\max}=30\GeV^{-1}$ for charm and $20\GeV^{-1}$ for bottom, and the tridiagonal Hamiltonian is diagonalized exactly. Doubling $N$ changes no level by more than $0.01\MeV$, and increasing $r_{\max}$ changes nothing at that precision (\ref{app:numerics}).

\subsection{Central potentials}

The first two models use the Cornell form~\cite{Eichten:1978tg}
\begin{equation}
V_{\rm C}(r)=-\frac{\kappa}{r}+\sigma r+V_0 .
\label{eq:cornell}
\end{equation}
Model A allows $\kappa$, $\sigma$ and $V_0$ to differ between charm and bottom (six parameters). Model B imposes a flavor-universal $\kappa$ and $\sigma$ and keeps one offset per flavor (four parameters). The flavor-dependent offsets carry no dynamics; they absorb the convention used for the constituent masses.

Model C replaces the constant Coulomb strength by a one-loop running coupling regulated in the infrared by a background mass $M_B$, in the spirit of Richardson~\cite{Richardson:1978bt},
\begin{align}
V_{\rm R}(r)&=-\frac{4}{3}\frac{\alpha_{\rm eff}(r)}{r}+\sigma r+V_0,\label{eq:running}\\
\alpha_{\rm eff}(r)&=\frac{4\pi}{\beta_0\ln\!\left[(r^{-2}+M_B^2)/\Lambda^2\right]},\qquad \beta_0=11-\tfrac{2}{3}n_f,\nonumber
\end{align}
with $n_f=3$ for both flavors. This is a simplification: the typical momenta are below about $1.5\GeV$, close to the charm threshold, and the choice mainly affects the meaning of $\Lambda$, which is in any case an effective parameter. The coupling freezes at $\alpha_{\rm eff}(\infty)=4\pi/[\beta_0\ln(M_B^2/\Lambda^2)]$. The parameters $\Lambda$ and $\sigma$ are universal, the offsets are flavor dependent, and $M_B$ is profiled as described in Sect.~\ref{sec:coupling}; we count it as a fifth parameter. Model C is phenomenological. It contains neither the two-loop running nor the renormalon subtraction of modern static-energy calculations~\cite{Assi:2026}, and $\Lambda$ should not be read as $\Lambda_{\overline{\rm MS}}$.

\subsection{Spin-dependent interactions}
\label{sec:spinmodel}

Model D follows Barnes, Godfrey and Swanson~\cite{Barnes:2005pb}. A vector Coulomb term and a scalar linear term generate, at order $1/m_Q^2$, the spin--spin, spin--orbit and tensor interactions
\begin{align}
V_{SS}&=\frac{32\pi\alpha_s}{9m_Q^2}\left(\frac{\varsigma}{\sqrt\pi}\right)^3 e^{-\varsigma^2r^2}\,\mathbf S_Q\!\cdot\!\mathbf S_{\bar Q},\nonumber\\
V_{LS}&=\frac{1}{m_Q^2}\left(\frac{2\alpha_s}{r^3}-\frac{b}{2r}\right)\mathbf L\!\cdot\!\mathbf S,\qquad
V_{T}=\frac{4\alpha_s}{m_Q^2r^3}\,T,
\label{eq:spin}
\end{align}
added to $-4\alpha_s/(3r)+br+V_0$. The contact term is smeared by a Gaussian of width $\varsigma^{-1}$. We include $V_{SS}$ in the radial Hamiltonian of each spin channel, so that singlet and triplet states have different wavefunctions, and add $V_{LS}$ and $V_T$ as first-order shifts. With $T=S_{12}/12$ and $S_{12}=3(\boldsymbol\sigma_1\!\cdot\!\hat{\mathbf r})(\boldsymbol\sigma_2\!\cdot\!\hat{\mathbf r})-\boldsymbol\sigma_1\!\cdot\!\boldsymbol\sigma_2$, the triplet expectation values are $\langle T\rangle=-\ell/[6(2\ell+3)]$, $1/6$ and $-(\ell+1)/[6(2\ell-1)]$ for $J=\ell+1$, $\ell$ and $\ell-1$; the $(2J+1)$-weighted sums of $\langle T\rangle$ and of $\langle\mathbf L\!\cdot\!\mathbf S\rangle$ both vanish, so the spin-averaged mass of a multiplet is set by the central potential and the contact term alone. Model D has four parameters per flavor, $(\alpha_s,b,\varsigma,V_0)$.

\section{Inverse calibration}
\label{sec:inverse}

\subsection{Experimental input}

All masses and widths are taken from the 2026 edition of the Review of Particle Physics~\cite{PDG:2026}. For the central models we use spin-averaged levels, $\bar M=\sum_J(2J+1)M_J/\sum_J(2J+1)$, including the singlet $h_Q(nP)$ states. We retain only levels below the $D\bar D$ and $B\bar B$ thresholds: $1S$, $1P$ and $2S$ for charmonium and $1S$, $1P$, $2S$, $1D$, $2P$ and $3S$ for bottomonium. Three of them need care. The $\eta_b(2S)$ is omitted from the PDG summary tables. We use the Belle mass~\cite{Mizuk:2012pb}, with a $4\MeV$ uncertainty, in the $2S$ centroid; an analysis of CLEO data found a signal about $25\MeV$ lower~\cite{Dobbs:2012zn}, so this centroid is less secure than the others. For the incomplete bottomonium \(1D\) and \(3S\) multiplets, we use
the measured \(\Upsilon_2(1D)\) and \(\Upsilon(3S)\) masses as
proxies for the corresponding spin-averaged masses. To allow for
possible differences between the measured masses and the multiplet
centroids, we add allowances of \(3\) and \(5~\mathrm{MeV}\),
respectively, in quadrature with the experimental uncertainties.
The resulting input uncertainties are \(3.31\) and
\(5.02~\mathrm{MeV}\). Table~\ref{tab:levels} lists the nine calibration inputs.
Halving or doubling both allowances and refitting models A--C,
with \(M_B=2.0~\mathrm{GeV}\) fixed for model C, changes any fitted
mass by at most \(1.30~\mathrm{MeV}\) and the fitted theory
uncertainty by at most \(0.50~\mathrm{MeV}\).

\subsection{Loss, gradients and theory uncertainty}

For a parameter vector $\theta$ the loss is
\begin{equation}
\chi^2(\theta)=\sum_i\frac{\left[M_i(\theta)-M_i^{\rm exp}\right]^2}{\delta_i^2+\stth^2},
\label{eq:chi2}
\end{equation}
Here \(\delta_i\) is the input mass uncertainty, which includes the
proxy allowance where applicable, and \(\sigma_{\mathrm{th}}\) is
the common theory uncertainty. Experimental errors are well below $1\MeV$ for most levels, while a nonrelativistic single-channel potential cannot be expected to reach that precision; without $\stth$ the fit would be driven by the most precisely measured states rather than by the physics. We fix $\stth$ by requiring $\chi^2_{\min}/\mathrm{dof}=1$, which is possible only when the number of levels exceeds the number of parameters. The fitted $\stth$ then tells how far the model is from the data in the units of the data, and it can be compared across models with different numbers of parameters.

Each mass is an eigenvalue of a parameter-dependent Hamiltonian, and its gradient follows exactly from the Hellmann--Feynman theorem~\cite{Feynman:1939zza},
\begin{equation}
\frac{\partial M_{n\ell}}{\partial\theta_a}=\int_0^{r_{\max}}u_{n\ell}^2(r)\,\frac{\partial V}{\partial\theta_a}\,dr .
\label{eq:hf}
\end{equation}
For the Cornell form the derivatives are $\langle -1/r\rangle$, $\langle r\rangle$ and $1$; for model C, $\partial V/\partial\Lambda$ follows from Eq.~(\ref{eq:running}). These analytic Jacobians drive a trust-region least-squares minimization. One could wrap the same gradients in a neural network that maps a flavor label to the parameters, but with two possible inputs such a network only reparameterizes two parameter vectors and converges to the same minimum as direct least squares, which we verified. We therefore calibrate the parameters directly and reserve the neural methods for the functional problem of Sect.~\ref{sec:neural}, where they are not redundant.

The covariance of the parameters is estimated from the Jacobian at the minimum, $C=(J^{\mathsf T}WJ)^{-1}$ with $W=\mathrm{diag}[(\delta_i^2+\stth^2)^{-1}]$. Predictivity is measured by leave-one-out cross-validation (LOO): each level is removed, the model is refitted to the rest, and the removed level is predicted from the refitted parameters.

\section{Spectra}
\label{sec:spectra}

\subsection{Spin-averaged levels}

\begin{table*}[t]
\caption{Spin-averaged levels below the open-flavor thresholds (MeV) and residuals $M_{\rm model}-M_{\rm exp}$ of models A, B and C, in-sample and from leave-one-out cross-validation. For model A the charm parameters cannot be determined with one of the three charm levels removed, and no LOO value is given. The bottomonium \(1D\) and \(3S\) entries use the measured
\(\Upsilon_2(1D)\) and \(\Upsilon(3S)\) masses as proxies for the
spin-averaged masses. The values in parentheses give the input
uncertainties \(\delta_i\) in MeV.}
\label{tab:levels}
\centering
\begin{tabular}{lc rr rr rr}
\toprule
 & & \multicolumn{2}{c}{A} & \multicolumn{2}{c}{B} & \multicolumn{2}{c}{C}\\
Level & $\bar M_{\rm exp}$ & fit & LOO & fit & LOO & fit & LOO\\
\midrule
$c\bar c$ 1S & 3068.70(0.08) & -0.0 & -- & +10.5 & +25.4 & +10.2 & +24.3 \\
$c\bar c$ 1P & 3525.37(0.05) & +0.0 & -- & -21.0 & -32.9 & -13.2 & -21.7 \\
$c\bar c$ 2S & 3674.02(0.15) & +0.0 & -- & +10.5 & +26.9 & +3.0 & +8.9 \\
$b\bar b$ 1S & 9444.98(0.51) & +0.2 & +3.2 & -4.3 & -50.8 & -5.8 & -49.4 \\
$b\bar b$ 1P & 9899.73(0.28) & +7.6 & +19.7 & +10.0 & +16.5 & -1.0 & -1.4 \\
$b\bar b$ 2S & 10017.30(1.07) & -7.3 & -8.9 & -7.2 & -8.7 & +7.9 & +9.9 \\
$b\bar b$ 1D & 10163.70(3.31) & -8.9 & -13.1 & -6.5 & -9.3 & -3.6 & -5.3 \\
$b\bar b$ 2P & 10260.13(0.40) & +5.4 & +8.0 & +6.2 & +8.4 & -1.1 & -1.5 \\
$b\bar b$ 3S & 10355.10(5.02) & +2.5 & +6.7 & +1.5 & +2.4 & +4.2 & +6.7 \\
\bottomrule
\end{tabular}
\end{table*}

\begin{table*}[t]
\caption{Parameters of the central potentials (charm, bottom where they differ), number of parameters $k$, theory uncertainty $\stth$ that gives $\chi^2/\mathrm{dof}=1$, in-sample r.m.s.\ residual and r.m.s.\ LOO prediction error for the six bottomonium levels (MeV). $\Lambda$ and $V_0$ in GeV, $\sigma$ in GeV$^2$. Model C uses $M_B=2.0\GeV$ and $n_f=3$.}
\label{tab:params}
\centering
\small
\setlength{\tabcolsep}{3pt}
\begin{tabular}{l l l l c c c c}
\toprule
Model & Coulomb & $\sigma$ & $V_0$ & $k$ & $\stth$ & r.m.s.\ fit & r.m.s.\ LOO ($\bb$)\\
\midrule
A & $\kappa_c=0.687(61)$, $\kappa_b=0.487(20)$ & $0.154(12)$, $0.187(9)$ & $-0.086(67)$, $-0.075(34)$ & 6 & 8.4 & 5.0 & 11.2 \\
B & $\kappa=0.498(26)$ & $0.184(10)$ & $-0.271(41)$, $-0.060(40)$ & 4 & 13.5 & 10.1 & 22.7 \\
C & $\Lambda=0.626(48)$ & $0.149(10)$ & $-0.047(52)$, $0.155(51)$ & 5 & 10.1 & 6.8 & 20.9 \\
\bottomrule
\end{tabular}
\end{table*}

\begin{figure*}[t]
\centering
\includegraphics[width=\textwidth]{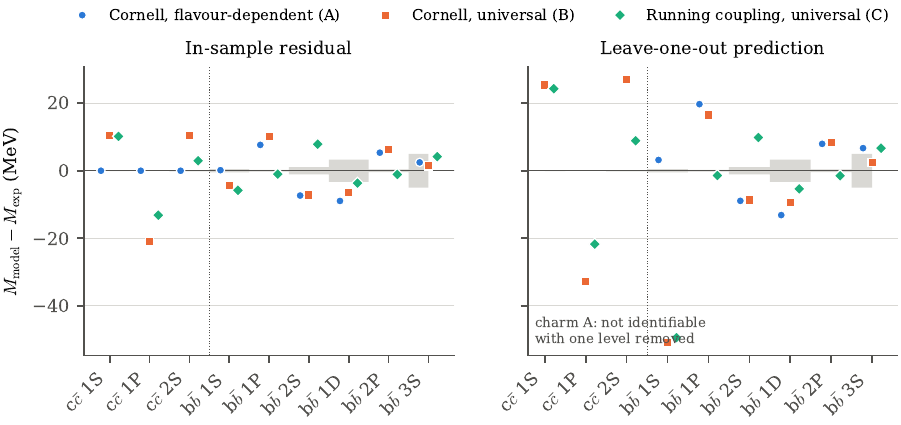}
\caption{Residuals of the central models for the nine spin-averaged levels below threshold. Left: in-sample fit. Right: leave-one-out prediction. Gray bands show the experimental uncertainty including the enlargements described in the text. The dotted line separates charmonium from bottomonium.}
\label{fig:spinavg}
\end{figure*}

Tables~\ref{tab:levels} and \ref{tab:params} and Fig.~\ref{fig:spinavg} summarize the central models. Model A reproduces the three charmonium levels exactly, as it must, and the six bottomonium levels with an r.m.s.\ residual of $6.1\MeV$. Its charm parameters, $\kappa_c=0.687$ and $\sigma_c=0.154\GeV^2$, are the same as in a three-level fit. With six bottomonium levels instead of three, the bottom parameters move to $\kappa_b=0.487(20)$ and $\sigma_b=0.187(9)\GeV^2$. The required theory uncertainty is $\stth=8.4\MeV$, set entirely by bottomonium.

Forcing a universal Cornell potential (model B) degrades the description. The theory uncertainty grows to $13.5\MeV$, the charmonium $1P$ level misses by $21\MeV$, and the LOO error for bottomonium doubles. The tension is well known: a single Coulomb coefficient cannot serve two systems whose wavefunctions sample very different distances.

Model C removes most of that tension with one parameter more than B and one fewer than A. Its theory uncertainty is $10.1\MeV$, and the charmonium residuals drop to $10$, $-13$ and $3\MeV$. The LOO errors of B and C for bottomonium are dominated by the $1S$ level. Removing $\Upsilon(1S)$ and $\eta_b(1S)$ leaves the short-distance part of a universal potential constrained only by the charmonium ground state, and the prediction misses by about $50\MeV$; for the other five levels model C predicts within $10\MeV$. Parameter correlations are strong in every model, with $|\rho|$ between 0.82 and 0.99 among $\kappa$ (or $\Lambda$), $\sigma$ and the offsets, and the full correlation matrices are supplied with the code.

\subsection{What the running coupling explains}
\label{sec:coupling}

\begin{figure*}[t]
\centering
\includegraphics[width=\textwidth]{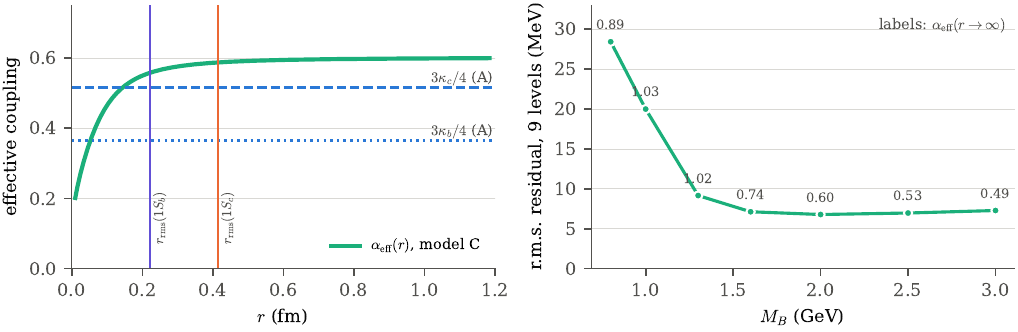}
\caption{Left: effective coupling of model C (solid) and constant couplings $3\kappa_Q/4$ of model A for charm (dashed) and bottom (dotted). Vertical lines mark the r.m.s.\ radii of the $1S$ states in model C. Right: r.m.s.\ residual of the universal running-coupling fit to the nine levels as a function of the background mass $M_B$; labels give the frozen coupling $\alpha_{\rm eff}(\infty)$.}
\label{fig:coupling}
\end{figure*}

In the left panel of Fig.~\ref{fig:coupling} the effective coupling $\alpha_{\rm eff}(r)$ of the fitted potential is compared with the constant couplings $3\kappa_Q/4$ of model A. At the r.m.s.\ radius of the bottomonium ground state, $0.22\fm$, the running coupling is about 0.56; at the charmonium radius, $0.41\fm$, it has nearly saturated at 0.59. Model A needs $3\kappa_c/4=0.52$ and $3\kappa_b/4=0.37$. Neither set of numbers is a measurement of $\alpha_s$, yet the ordering has a physical origin. A potential whose coupling grows with distance produces a stronger average Coulomb attraction in the larger system, and a fit with constant couplings mimics this by assigning $\kappa_c>\kappa_b$. 

The right panel of Fig.~\ref{fig:coupling} profiles the fit over $M_B$. For $M_B\le1.3\GeV$ the frozen coupling is close to or above unity and the description degrades, with r.m.s.\ residuals of at least $9\MeV$ that reach $28\MeV$ at $M_B=0.8\GeV$. Between $1.6$ and $3\GeV$ the r.m.s.\ residual stays within $0.5\MeV$ of its minimum while $\alpha_{\rm eff}(\infty)$ falls from 0.74 to 0.49. We adopt $M_B=2.0\GeV$, where $\alpha_{\rm eff}(\infty)=0.60$. The data therefore prefer a moderate infrared coupling, but they do not fix it to better than about 20\%. Choices near $M_B=1.3\GeV$, which give $\alpha_{\rm eff}(\infty)>1$, lie at the edge of the acceptable region and are not required by the data.

\subsection{Spin-resolved states}

\begin{table}[t]
\caption{Parameters of the spin-dependent model D, theory uncertainty, in-sample r.m.s.\ residual and r.m.s.\ LOO error (MeV).}
\label{tab:spinparams}
\centering
\scriptsize
\setlength{\tabcolsep}{1.6pt}
\begin{tabular}{l c c c c c c c}
\toprule
 & $\alpha_s$ & $b$ & $\varsigma$ & $V_0$ & $\stth$ & fit & LOO\\
 & & (GeV$^2$) & (GeV) & (GeV) & & & \\
\midrule
$c\bar c$ & $0.536(28)$ & $0.148(9)$ & $1.14(12)$ & $-0.055(43)$ & 9.0 & 6.4 & 13.1 \\
$b\bar b$ & $0.359(9)$ & $0.190(5)$ & $2.73(47)$ & $-0.089(18)$ & 7.0 & 6.0 & 8.6 \\
\bottomrule
\end{tabular}
\end{table}

\begin{table}[t]
\caption{Model D masses for the states used in the calibration (MeV): experiment, fit, in-sample residual and LOO residual.}
\label{tab:spinstates}
\centering
\footnotesize
\setlength{\tabcolsep}{3pt}
\begin{tabular}{l c r r r r}
\toprule
State & $n^{2S+1}L_J$ & Exp. & Fit & $\Delta$ & $\Delta_{\rm LOO}$\\
\midrule
$\eta_c(1S)$ & $1^{1}S_{0}$ & 2984.09 & 2982.0 & -2.1 & -19.6 \\
$J/\psi$ & $1^{3}S_{1}$ & 3096.90 & 3091.8 & -5.1 & -16.5 \\
$\chi_{c0}(1P)$ & $1^{3}P_{0}$ & 3415.50 & 3430.4 & +14.9 & +20.3 \\
$\chi_{c1}(1P)$ & $1^{3}P_{1}$ & 3510.67 & 3510.3 & -0.4 & -0.4 \\
$h_c(1P)$ & $1^{1}P_{1}$ & 3525.37 & 3520.2 & -5.1 & -6.8 \\
$\chi_{c2}(1P)$ & $1^{3}P_{2}$ & 3556.17 & 3559.9 & +3.7 & +9.3 \\
$\eta_c(2S)$ & $2^{1}S_{0}$ & 3637.80 & 3637.5 & -0.3 & -0.7 \\
$\psi(2S)$ & $2^{3}S_{1}$ & 3686.10 & 3680.5 & -5.6 & -13.4 \\
\hline
$\eta_b(1S)$ & $1^{1}S_{0}$ & 9398.70 & 9400.1 & +1.4 & +12.5 \\
$\Upsilon(1S)$ & $1^{3}S_{1}$ & 9460.40 & 9458.5 & -1.9 & -11.5 \\
$\chi_{b0}(1P)$ & $1^{3}P_{0}$ & 9859.44 & 9867.6 & +8.2 & +9.7 \\
$\chi_{b1}(1P)$ & $1^{3}P_{1}$ & 9892.78 & 9896.0 & +3.2 & +4.0 \\
$h_b(1P)$ & $1^{1}P_{1}$ & 9899.30 & 9901.7 & +2.4 & +3.1 \\
$\chi_{b2}(1P)$ & $1^{3}P_{2}$ & 9912.21 & 9915.6 & +3.4 & +4.7 \\
$\eta_b(2S)$ & $2^{1}S_{0}$ & 9999.00 & 9991.0 & -8.0 & -9.8 \\
$\Upsilon(2S)$ & $2^{3}S_{1}$ & 10023.40 & 10012.8 & -10.6 & -11.9 \\
$\Upsilon_2(1D)$ & $1^{3}D_{2}$ & 10163.70 & 10150.3 & -13.4 & -15.6 \\
$\chi_{b0}(2P)$ & $2^{3}P_{0}$ & 10232.50 & 10232.7 & +0.2 & +0.2 \\
$\chi_{b1}(2P)$ & $2^{3}P_{1}$ & 10255.46 & 10256.7 & +1.2 & +1.4 \\
$h_b(2P)$ & $2^{1}P_{1}$ & 10259.80 & 10261.2 & +1.4 & +1.6 \\
$\chi_{b2}(2P)$ & $2^{3}P_{2}$ & 10268.65 & 10273.7 & +5.0 & +6.0 \\
$\Upsilon(3S)$ & $3^{3}S_{1}$ & 10355.10 & 10360.2 & +5.1 & +8.6 \\
\bottomrule
\end{tabular}
\end{table}

\begin{figure*}[t]
\centering
\includegraphics[width=\textwidth]{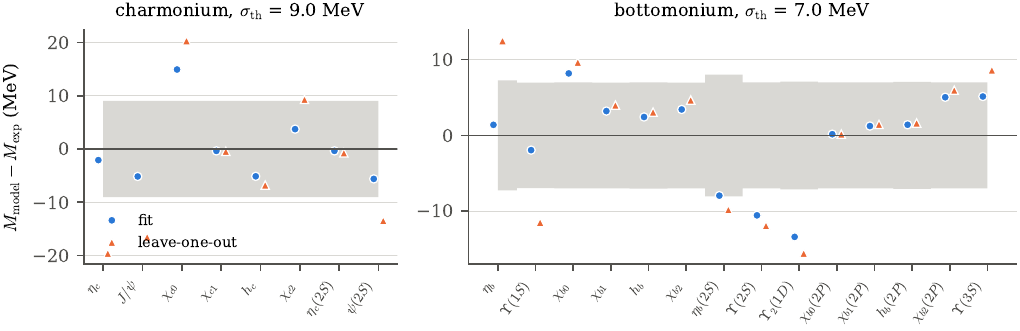}
\caption{Residuals of the spin-dependent model D for the states used in the calibration. Circles: in-sample; triangles: leave-one-out. The gray band is $\pm(\delta_i^2+\stth^2)^{1/2}$.}
\label{fig:spin}
\end{figure*}

Model D is fitted separately to the eight charmonium and fourteen bottomonium states below threshold (Tables~\ref{tab:spinparams} and \ref{tab:spinstates}, Fig.~\ref{fig:spin}). The charmonium parameters, $\alpha_s=0.536(28)$, $b=0.148(9)\GeV^2$ and $\varsigma=1.14(12)\GeV$, agree with those found by Barnes, Godfrey and Swanson ($0.5461$, $0.1425\GeV^2$, $1.0946\GeV$) with a slightly different charm mass~\cite{Barnes:2005pb}, which serves as an independent check of our implementation. The theory uncertainty is $9.0\MeV$ for charmonium and $7.0\MeV$ for bottomonium. The largest charmonium residual belongs to the $\chi_{c0}$, $15\MeV$ too heavy, a known consequence of treating the spin--orbit and tensor terms at first order with a scalar confining force. In bottomonium the $2S$ and $1D$ levels come out 8 to $13\MeV$ too light while the $2P$ triplet is reproduced within $5\MeV$, so the residual pattern is not random. The bottomonium smearing parameter, $\varsigma=2.7\pm0.5\GeV$, is poorly constrained because the only hyperfine splittings that enter are those of the $1S$ and $2S$ states, and the second rests on a single measurement.

The LOO errors are larger than the in-sample residuals, as expected, but none exceeds $16\MeV$ in bottomonium. In charmonium removing either $1S$ state degrades the hyperfine splitting markedly, with LOO residuals near $-20\MeV$ for $\eta_c(1S)$ and $-17\MeV$ for $J/\psi$, because the contact interaction is then fixed by the $2S$ pair alone.

\section{Observables outside the fits}
\label{sec:observables}

\subsection{Electronic widths}

The leading-order width of a vector $nS$ state into $e^+e^-$~\cite{VanRoyen:1967nq},
\begin{equation}
\Gamma_{ee}^{\rm LO}(nS)=\frac{4\alpha^2e_Q^2\,|R_{nS}(0)|^2}{M_{nS}^2},
\label{eq:gee}
\end{equation}
requires the radial wavefunction at the origin; $M_{nS}$ is the model mass. A finite-difference wavefunction has no sample at $r=0$, and extrapolating it is sensitive to the grid. We use instead the exact relation $|R_{nS}(0)|^2=m_Q\langle dV/dr\rangle$~\cite{Eichten:1995ch}, which holds for any $S$-wave eigenstate of Eq.~(\ref{eq:schr}) and is evaluated with the full wavefunction.

The absolute widths of Table~\ref{tab:gee} exceed experiment by factors of 1.6 to 2.4 for $J/\psi$ and 1.3 to 2.1 for $\Upsilon(1S)$. This is expected: the QCD correction to Eq.~(\ref{eq:gee}) is large and negative, and relativistic corrections are sizable in charmonium~\cite{Brambilla:2010cs}. The ratio $\Gamma_{ee}(nS)/\Gamma_{ee}(1S)$ is a cleaner test, since the leading short-distance correction is common to all radial excitations and cancels. Table~\ref{tab:gee} and Fig.~\ref{fig:decays} (left) show that model C gives $0.424$ and model D $0.421$ for charmonium, against the measured $0.421(11)$. Model B misses by more than five standard deviations. All four models undershoot the bottomonium ratios, by 7\% to 16\%; model D comes closest with $0.421$ and $0.308$ against $0.457(10)$ and $0.331(7)$. None of the potentials captures how fast $|R_{nS}(0)|^2$ falls with $n$ in bottomonium.

\begin{table}[t]
\caption{Leading-order electronic widths of the $1S$ vector states (keV) and width ratios. Experimental ratios use PDG 2026 widths with uncorrelated errors.}
\label{tab:gee}
\centering
\scriptsize
\setlength{\tabcolsep}{2pt}
\begin{tabular}{l c c c c c}
\toprule
 & $J/\psi$ & $\Upsilon(1S)$ & $\frac{\psi(2S)}{J/\psi}$ & $\frac{\Upsilon(2S)}{\Upsilon(1S)}$ & $\frac{\Upsilon(3S)}{\Upsilon(1S)}$\\
\midrule
A & 13.51 & 2.71 & 0.401 & 0.398 & 0.288 \\
B & 9.49 & 2.83 & 0.481 & 0.389 & 0.279 \\
C & 8.64 & 1.69 & 0.424 & 0.403 & 0.284 \\
D & 12.23 & 2.41 & 0.421 & 0.421 & 0.308 \\
\hline PDG 2026 & 5.53(10) & 1.340(18) & 0.421(11) & 0.457(10) & 0.331(7) \\
\bottomrule
\end{tabular}
\end{table}

\subsection{Electric-dipole transitions}

For transitions between spin-triplet states we use
\begin{equation}
\Gamma_{E1}=\frac{4}{3}\,C_{fi}\,\alpha\,e_Q^2\,E_\gamma^3\,|\langle f|r|i\rangle|^2,
\label{eq:e1}
\end{equation}
with $C_{fi}=\max(\ell_i,\ell_f)(2J_f+1)\{\ell_f\,J_f\,1;\,J_i\,\ell_i\,1\}^2$, which equals $1/3$ for $n^3P_J\to n'^3S_1$ and $(2J_f+1)/9$ for $n^3S_1\to n'^3P_J$~\cite{Eichten:1978tg,Barnes:2005pb}. The photon energy is computed from the measured masses, so that the comparison tests the overlap integral alone. We omit the recoil factor $E_f/M_i$ included in Ref.~\cite{Barnes:2005pb}, which would lower the charmonium widths by 3\% to 12\% and the bottomonium ones by at most 2\%; it reduces, but does not remove, the discrepancies discussed below. The experimental widths are products of PDG branching fractions and total widths~\cite{PDG:2026}.

\begin{table*}[t]
\caption{E1 widths: photon energy (MeV), leading-order predictions of models A to D and experiment (keV). The experimental values are products of PDG 2026 branching fractions and total widths.}
\label{tab:e1}
\centering
\begin{tabular}{l c c c c c c}
\toprule
Transition & $E_\gamma$ & A & B & C & D & Exp.\\
\midrule
$\chi_{c0}(1P)$$\to\gamma$$J/\psi$ & 304 & 159 & 178 & 172 & 168 & 167(12) \\
$\chi_{c1}(1P)$$\to\gamma$$J/\psi$ & 389 & 335 & 376 & 363 & 354 & 278(17) \\
$\chi_{c2}(1P)$$\to\gamma$$J/\psi$ & 430 & 450 & 505 & 488 & 475 & 369(23) \\
$\psi(2S)$$\to\gamma$$\chi_{c0}(1P)$ & 261 & 64 & 57 & 61 & 65 & 30(1) \\
$\psi(2S)$$\to\gamma$$\chi_{c1}(1P)$ & 171 & 55 & 49 & 52 & 55 & 29(1) \\
$\psi(2S)$$\to\gamma$$\chi_{c2}(1P)$ & 128 & 38 & 34 & 36 & 38 & 28(1) \\
$\Upsilon(2S)$$\to\gamma$$\chi_{b0}(1P)$ & 163 & 1.54 & 1.55 & 1.38 & 1.51 & 1.22(16) \\
$\Upsilon(2S)$$\to\gamma$$\chi_{b1}(1P)$ & 130 & 2.35 & 2.37 & 2.11 & 2.31 & 2.21(22) \\
$\Upsilon(2S)$$\to\gamma$$\chi_{b2}(1P)$ & 111 & 2.43 & 2.44 & 2.17 & 2.38 & 2.29(22) \\
$\Upsilon(3S)$$\to\gamma$$\chi_{b0}(2P)$ & 122 & 1.61 & 1.63 & 1.57 & 1.57 & 1.20(16) \\
$\Upsilon(3S)$$\to\gamma$$\chi_{b1}(2P)$ & 99 & 2.60 & 2.63 & 2.53 & 2.54 & 2.56(34) \\
$\Upsilon(3S)$$\to\gamma$$\chi_{b2}(2P)$ & 86 & 2.84 & 2.87 & 2.76 & 2.77 & 2.66(41) \\
\bottomrule
\end{tabular}
\end{table*}

\begin{figure*}[t]
\centering
\includegraphics[width=\textwidth]{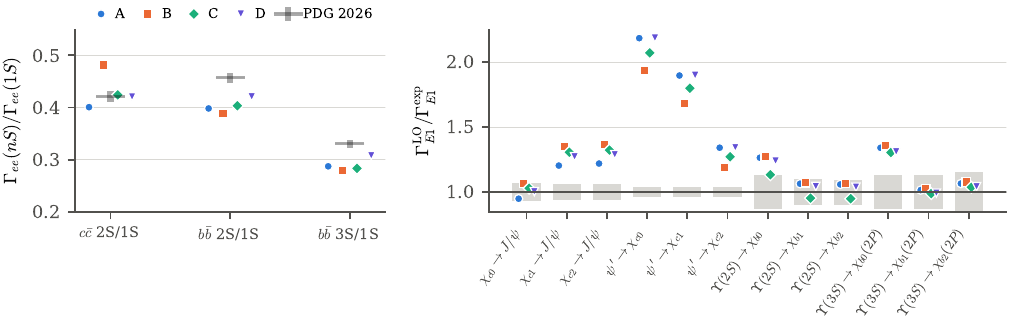}
\caption{Left: ratios of electronic widths in models A to D compared with experiment (horizontal bars). Right: ratio of the leading-order E1 width to the measured width; gray bands show the relative experimental uncertainty.}
\label{fig:decays}
\end{figure*}

Table~\ref{tab:e1} and Fig.~\ref{fig:decays} (right) separate the two systems. In bottomonium the $J=1$ and $J=2$ transitions agree with experiment within one standard deviation for every model. The two $J=0$ transitions are overestimated, with predictions between 1.4 and $1.6\keV$ against $1.22(16)$ and $1.20(16)\keV$. In charmonium, $\chi_{c0}\to\gamma J/\psi$ is reproduced, while $\chi_{c1}$ and $\chi_{c2}$ are overestimated by 20\% to 37\%, and $\psi(2S)\to\gamma\chi_{cJ}$ by factors between 1.2 and 2.2. The $2S\to1P$ overlap involves a radial node and is the result of a cancellation, so it is very sensitive to relativistic and coupled-channel corrections; nonrelativistic models are known to overestimate these rates for the same reason~\cite{Barnes:2005pb}. Calibration on masses alone leaves this sector unconstrained, and the four models differ among themselves by less than they differ from experiment.

\subsection{States above threshold}

\begin{table}[t]
\caption{States above the open-flavor thresholds (MeV). For models A to C the entry is the central level with the same $n\ell$; model D gives the $J$-resolved mass. These states are not used in any fit.}
\label{tab:above}
\centering
\footnotesize
\setlength{\tabcolsep}{3pt}
\begin{tabular}{l c c c c c}
\toprule
State & Exp. & A & B & C & D\\
\midrule
$\psi(3770)$ & 3773.7 & 3811 & 3801 & 3799 & 3794 \\
$\chi_{c2}(3930)$ & 3922.5 & 3959 & 3972 & 3946 & 3984 \\
$\psi(4040)$ & 4040.0 & 4091 & 4131 & 4088 & 4087 \\
$\Upsilon(4S)$ & 10579.4 & -- & -- & -- & 10644 \\
\bottomrule
\end{tabular}
\end{table}

The states $\psi(3770)$, $\chi_{c2}(3930)$ and $\psi(4040)$ are sometimes used as hold-out tests of charmonium potentials. Table~\ref{tab:above} shows our predictions for them. All models place these states 20 to $90\MeV$ too high, and model D places the $\Upsilon(4S)$ $65\MeV$ too high. A single-channel potential has no mechanism to lower states that couple to open meson pairs, and a screened confining term~\cite{Li:2009zu} or an explicit coupled-channel treatment~\cite{Barnes:2005pb} is needed, and we do not use these states to rank the potentials.

\section{Classical and quantum physics-informed surrogates}
\label{sec:neural}

\subsection{Variational formulation}

We now ask whether a classical neural network and a parameterized quantum circuit can find the bound states of the calibrated Hamiltonians without being shown the answer. We use the universal running-coupling potential (model C) for both flavors. Lengths are scaled as $x=r/r_s$ with $r_s=2.0\GeV^{-1}$ for charm and $1.2\GeV^{-1}$ for bottom, and energies by $\epsilon=1/(m_Qr_s^2)$, so that Eq.~(\ref{eq:schr}) becomes $-u''+[\ell(\ell+1)/x^2+V/\epsilon]u=(E/\epsilon)u$. The trial function is
\begin{equation}
u_\theta(x)=x^{\ell+1}e^{-x}N_\theta(x),
\label{eq:trial}
\end{equation}
which enforces the behavior at the origin; the exponential factor makes $u_\theta$ negligible at the edge of the collocation interval, $x_{\max}=6.0$ (charm) and $6.5$ (bottom). On $300$ collocation points we minimize
\begin{equation}
\mathcal L=\langle H\rangle_\theta+\frac{1}{x_{\max}}\left\|\frac{Hu_\theta-\langle H\rangle_\theta u_\theta}{\|u_\theta\|}\right\|^2+50\sum_k\frac{\langle u_\theta|u_k\rangle^2}{\|u_\theta\|^2},
\label{eq:loss}
\end{equation}
where $\langle H\rangle_\theta$ is the Rayleigh quotient on the collocation grid and the derivatives are taken by automatic differentiation. The first term drives the network to the lowest state allowed by the variational principle, the second enforces the differential equation locally, and the third keeps an excited state orthogonal to previously found states $u_k$. No reference wavefunction or energy enters the loss, in contrast with schemes that anchor the network to a numerical eigenfunction at fixed energy and therefore cannot fail. The $1S$ and $1P$ states are trained independently, and the $2S$ state is trained with the converged $1S$ network of the same seed in the orthogonality term.

\subsection{Architectures}

\begin{figure*}[t]
\centering
\includegraphics[width=\textwidth]{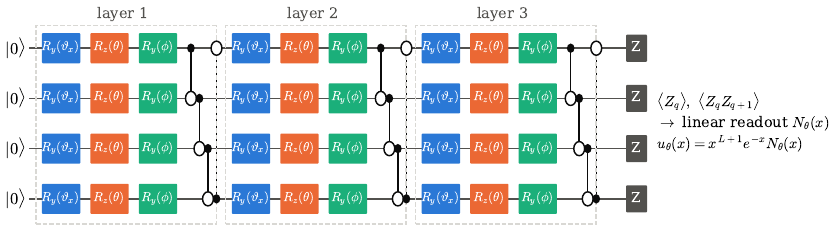}
\caption{Four-qubit circuit used as the quantum surrogate. Each layer encodes the scaled radius through $R_y(\vartheta_x)$ with $\vartheta_x=w_{\ell q}x+c_{\ell q}$, followed by trainable $R_z(\theta)$ and $R_y(\phi)$ rotations and a ring of CNOT gates. A linear readout of single- and two-qubit $Z$ expectation values gives $N_\theta(x)$ in Eq.~(\ref{eq:trial}).}
\label{fig:circuit}
\end{figure*}

The classical network $N_\theta$ is a perceptron with two hidden layers of 32 $\tanh$ units (1153 parameters). The quantum network is a statevector simulation of four qubits with three layers (Fig.~\ref{fig:circuit}). Each layer encodes the coordinate on every qubit $q$ through $R_y(w_{\ell q}x+c_{\ell q})$ with trainable $w$ and $c$, applies trainable $R_z$ and $R_y$ rotations and entangles the qubits with a ring of CNOT gates. Encoding the data in every layer, data re-uploading, enlarges the set of frequencies the circuit can represent~\cite{PerezSalinas:2020,Schuld:2021}. The output is a trainable linear combination of the four $\langle Z_q\rangle$ and four $\langle Z_qZ_{q+1}\rangle$ expectation values, for 57 parameters in total. Both models are trained with Adam~\cite{Kingma:2014} for 2000 epochs with a cosine learning-rate schedule (initial rates $10^{-2}$ and $2\times10^{-2}$) and five random seeds per state and flavor. Exact expectation values are used; shot noise and hardware noise are not simulated.

\subsection{Results}

\begin{table}[t]
\caption{Unsupervised surrogates for model C: number of seeds (out of five) with $|E_\theta-E_{\rm FD}|<1\MeV$, median $|E_\theta-E_{\rm FD}|$ in MeV and median infidelity $1-|\langle u_\theta|u_{\rm FD}\rangle|^2$ with respect to the finite-difference eigenfunction.}
\label{tab:pinn}
\centering
\footnotesize
\setlength{\tabcolsep}{2.4pt}
\begin{tabular}{l ccc ccc}
\toprule
 & \multicolumn{3}{c}{PINN (1153 par.)} & \multicolumn{3}{c}{PIQNN (57 par.)}\\
State & conv. & $|\Delta E|$ & $1-F$ & conv. & $|\Delta E|$ & $1-F$\\
\midrule
$c\bar c$ 1S & 5/5 & 0.001 & 2.8e-06 & 5/5 & 0.003 & 2.3e-06 \\
$c\bar c$ 2S & 3/5 & 0.012 & 9.5e-06 & 5/5 & 0.007 & 7.1e-06 \\
$c\bar c$ 1P & 5/5 & 0.002 & 2.0e-06 & 5/5 & 0.063 & 1.6e-04 \\
$b\bar b$ 1S & 5/5 & 0.010 & 1.7e-05 & 5/5 & 0.013 & 1.5e-05 \\
$b\bar b$ 2S & 5/5 & 0.008 & 1.9e-05 & 5/5 & 0.005 & 1.6e-05 \\
$b\bar b$ 1P & 5/5 & 0.002 & 5.3e-06 & 5/5 & 0.041 & 1.3e-04 \\
\bottomrule
\end{tabular}
\end{table}

\begin{figure*}[t]
\centering
\includegraphics[width=\textwidth]{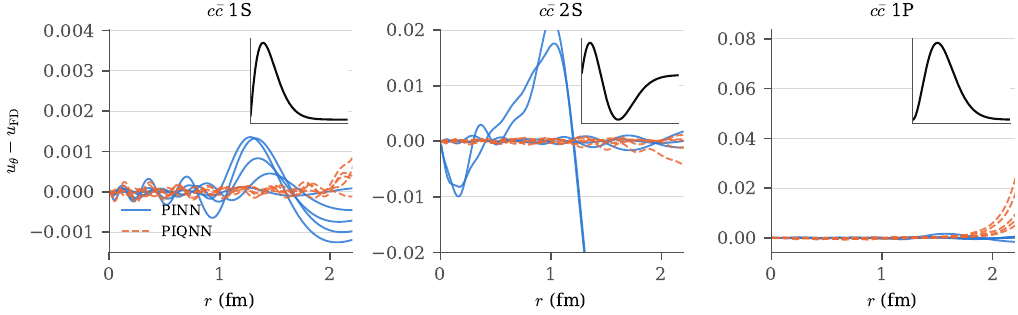}
\caption{Difference between the unsupervised surrogates and the finite-difference eigenfunction for the charmonium $1S$, $2S$ and $1P$ states of model C, for all five seeds (solid: PINN; dashed: PIQNN). Insets show the eigenfunction. In the $2S$ panel two PINN runs leave the vertical range; they correspond to the non-converged runs of Table~\ref{tab:pinn}.}
\label{fig:pinnwf}
\end{figure*}

\begin{figure*}[t]
\centering
\includegraphics[width=\textwidth]{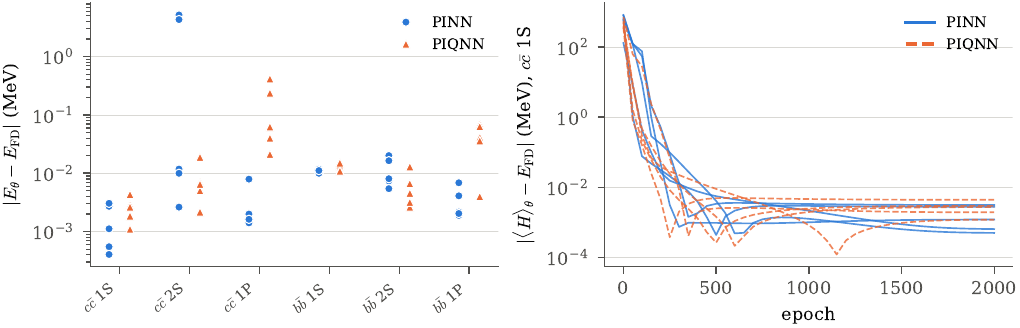}
\caption{Left: energy error of each of the 60 trainings. Right: convergence of the Rayleigh quotient towards the finite-difference energy for the charmonium $1S$ state, five seeds per method.}
\label{fig:pinnstats}
\end{figure*}

Table~\ref{tab:pinn} and Figs.~\ref{fig:pinnwf} and \ref{fig:pinnstats} collect the results of the 60 trainings. For the ground states both surrogates converge in every run. The median energy error is $1$ to $3\keV$ in charmonium and about $10\keV$ in bottomonium, where both networks land slightly below the finite-difference value; at that level the error is set by the quadrature of the Rayleigh quotient on 300 collocation points, not by the networks. The infidelity is of order $10^{-6}$ in charmonium and $10^{-5}$ in bottomonium for both.

The radially excited $2S$ state separates the two approaches. The circuit found it in all ten runs, with a median energy error of $7\keV$ in charmonium and $5\keV$ in bottomonium. The perceptron found it in eight runs, and in two charmonium runs it stopped $4.3$ and $5.2\MeV$ above the true level, with an infidelity of up to $8\times10^{-3}$. In those runs the network settled on a function that was nearly orthogonal to the $1S$ state but had its node displaced (Fig.~\ref{fig:pinnwf}, center), a local minimum of Eq.~(\ref{eq:loss}) that the larger and more flexible model is free to occupy.

The $1P$ state reverses the ranking. The perceptron reaches $2\keV$, while the circuit stops at a median of $63\keV$ in charmonium and $41\keV$ in bottomonium, with infidelities of about $10^{-4}$. Figure~\ref{fig:pinnwf} (right) locates the problem: the circuit reproduces the wavefunction up to about $1.3\fm$ and deviates in the tail. The circuit output is a bounded trigonometric polynomial of the encoded coordinate, and with the envelope $x^{2}e^{-x}$ it has difficulty reproducing the faster decay that the linear potential imposes at large distance. A better envelope or an encoding with a wider range of frequencies should remove this limitation, and the trial function of Eq.~(\ref{eq:trial}) is the first thing we would change.

The circuit uses twenty times fewer parameters than the perceptron. Its simulation on a classical processor, however, costs about $170\,$s per state on one CPU core against $5\,$s for the perceptron, because every evaluation propagates a statevector and its derivatives through 48 gates; this timing says nothing about execution on quantum hardware, where shot noise and gate errors would enter and are not simulated here. Five seeds are enough to reveal the failure modes described above but not to rank the two methods with statistical confidence where their errors are within a factor of two.

\section{The top-pair threshold}
\label{sec:top}

\begin{figure}[t]
\centering
\includegraphics[width=\columnwidth]{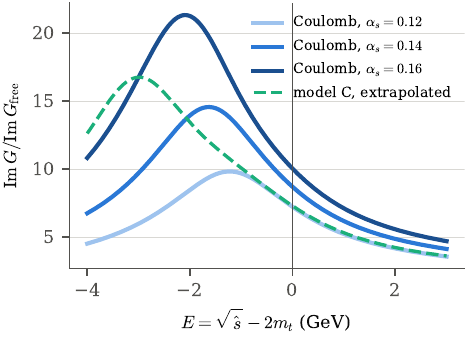}
\caption{$S$-wave response $\mathrm{Im}\,G(0,0;E+i\Gamma_t)$ relative to the free response, for a Coulomb potential with three values of $\alpha_s$ and for the running-coupling potential of model C extrapolated to the top scale. $m_t=172.6\GeV$, $\Gamma_t=1.42\GeV$.}
\label{fig:top}
\end{figure}

CMS and ATLAS have observed an excess of top-pair events just below threshold, consistent with color-singlet quasi-bound toponium~\cite{CMS:2025kzt,ATLAS:2026,CMS:2026lj}, as anticipated long ago~\cite{Fadin:1987wz,Hagiwara:2008df,Kiyo:2008bv} and modeled in recent simulations~\cite{Fuks:2021xje,Fuks:2024yjj,Sjostrand:2026}. Because the top width, $\Gamma_t=1.42^{+0.19}_{-0.15}\GeV$~\cite{PDG:2026}, is comparable to the would-be binding energy, there are no narrow levels, and the relevant quantity is the Green function at complex energy $E+i\Gamma_t$. We solve $(H-E-i\Gamma_t)\,g=\delta$ on a radial grid of $6000$ points in a box of $6\GeV^{-1}$, with $m_t=172.6\GeV$~\cite{PDG:2026}, and show the $S$-wave response $\mathrm{Im}\,G(0,0;E+i\Gamma_t)$ normalized to the free response on the same grid (Fig.~\ref{fig:top}). For a pure Coulomb potential the numerical $1S$ binding energy agrees with the analytic $-m_t(C_F\alpha_s)^2/4$ to $0.2\MeV$, and the peak of the response moves from $-1.2$ to $-2.1\GeV$ as $\alpha_s$ goes from 0.12 to 0.16.

The relevant distance is the Bohr radius, $2/(m_tC_F\alpha_s)\approx0.06\GeV^{-1}\approx0.012\fm$, nearly a factor of 20 below the size of the $\Upsilon(1S)$. Extrapolated to that distance, the running coupling of model C gives $\alpha_{\rm eff}\approx0.21$, larger than the value expected from QCD at the corresponding soft scale, and it places the $1S$ pole near $-2.9\GeV$ and the peak of the response near $-3.0\GeV$. The reason is that model C was calibrated where the coupling has nearly frozen and carries no information about the ultraviolet. The confining term is irrelevant at these distances. A potential tuned to charmonium and bottomonium is therefore not a tool for toponium, which requires the perturbative static potential at higher orders with a consistent top-mass scheme, matching to the hard production process and convolution with parton luminosities~\cite{Kiyo:2008bv,Fuks:2024yjj,Sjostrand:2026}. We do not attempt a comparison with the measured cross sections, which are model-dependent fits to analysis-specific signal templates~\cite{CMS:2025kzt,ATLAS:2026}.

\section{Conclusions}
\label{sec:conclusions}

Calibrating quarkonium potentials on all levels below threshold, with a theory uncertainty set by the data and a cross-validated measure of predictivity, changes the picture that a three-level fit gives. Exact agreement at the calibration points disappears, and in its place come interpretable numbers: a Cornell potential with flavor-dependent parameters needs about $8\MeV$ of theory uncertainty, and a universal potential with a frozen running coupling needs $10\MeV$ with one parameter fewer. The running coupling turns the empirical inequality $\kappa_c>\kappa_b$ into a consequence of the different sizes of the two systems, while the data constrain the infrared value of the coupling only to $\alpha_{\rm eff}(\infty)\approx0.5$--$0.75$.

Observables that never entered the fits tell the models apart more sharply than the masses do. The ratio of charmonium electronic widths favors the running coupling and the spin-dependent model, the bottomonium E1 widths with $J=1,2$ are reproduced by every model, and the $\psi(2S)\to\gamma\chi_{cJ}$ rates expose the limits of a nonrelativistic single-channel description. States above threshold mark where coupled channels take over and should not be used to rank potentials.

For the neural surrogates, removing the anchor to the numerical solution is what turns the comparison into a test. Trained only through the variational principle, the Schr\"odinger residual and an orthogonality penalty, the four-qubit circuit and the perceptron both find the $1S$ states of realistic quarkonium Hamiltonians at the $10\keV$ level. The circuit converged to the charmonium $2S$ state in every run, where the perceptron failed in two of five, while the perceptron describes the $1P$ tail far better. With twenty times fewer parameters, the circuit is a compact trial function whose present weakness is traceable to its envelope and encoding. Running the same benchmark with shot noise, on hardware, and with the potential parameters trained jointly with the wavefunctions are the natural next steps, together with a spin-dependent model solved beyond first order with coupled channels.

\paragraph{Funding.}
A.R. Acknowledges the support from Secretar\'ia de Ciencia, Humanidades, Tecnonog\'ia e Innovaci\'on (M\'exico)  and CIC-UMSNH (M\'exico) under grants CBF-2026-465 and 18371, respectively. Also the authors extend their
appreciation to the Deanship of Research and Graduate Studies at King Khalid University for funding this
work through Large Research Project under grant num-
ber RGP2/155/46.
\paragraph{Data and code availability.}
Data and code will be made available upon reasonable request.

\paragraph{Author contributions.}
All authors contributed to modeling and simulation. All authors reviewed and approved the final text.

\paragraph{Conflict of interest.}
The authors declare no conflict of interest.

\appendix
\section{Numerical convergence}
\label{app:numerics}

At fixed model-C parameters, the charmonium $1S$, $2S$, $3S$, $1P$ and $2P$ levels computed with $N=500$, $1000$, $2000$, $3000$ and $6000$ nodes change by at most $0.25\MeV$ between $500$ and $6000$ nodes and by less than $0.01\MeV$ between $3000$ and $6000$; bottomonium behaves the same way, with a maximum change of $0.25\MeV$ from $500$ to $6000$ nodes. Varying $r_{\max}$ between $15$ and $40\GeV^{-1}$ at constant grid spacing leaves all levels unchanged at the $10^{-3}\MeV$ level. Discretization errors are therefore negligible compared with the theory uncertainties of Table~\ref{tab:params}. As a cross-check, inserting the parameters of a three-level Cornell fit, $(\kappa,\sigma,V_0)=(0.686,\,0.154\GeV^2,\,-0.086\GeV)$ for charm and $(0.448,\,0.214\GeV^2,\,-0.157\GeV)$ for bottom, into the solver gives $3.811$, $3.960$ and $4.092\GeV$ for the charmonium $1D$, $2P$ and $3S$ levels and $10.159$, $10.281$ and $10.386\GeV$ for the bottomonium ones, both at $N=280$ and at $N=3000$.

\IfFileExists{spphys.bst}{\bibliographystyle{spphys}}{\bibliographystyle{unsrtnat}}
\bibliography{refs}

@article{Eichten:1978tg,
  author = {Eichten, E. and Gottfried, K. and Kinoshita, T. and Lane, K. D. and Yan, T.-M.},
  title = {Charmonium: The model},
  journal = {Phys. Rev. D}, volume = {17}, pages = {3090}, year = {1978},
  doi = {10.1103/PhysRevD.17.3090}}

@article{Eichten:1979ms,
  author = {Eichten, E. and Gottfried, K. and Kinoshita, T. and Lane, K. D. and Yan, T.-M.},
  title = {Charmonium: Comparison with experiment},
  journal = {Phys. Rev. D}, volume = {21}, pages = {203}, year = {1980},
  doi = {10.1103/PhysRevD.21.203}}

@article{Godfrey:1985xj,
  author = {Godfrey, S. and Isgur, N.},
  title = {Mesons in a relativized quark model with chromodynamics},
  journal = {Phys. Rev. D}, volume = {32}, pages = {189}, year = {1985},
  doi = {10.1103/PhysRevD.32.189}}

@article{Barnes:2005pb,
  author = {Barnes, T. and Godfrey, S. and Swanson, E. S.},
  title = {Higher charmonia},
  journal = {Phys. Rev. D}, volume = {72}, pages = {054026}, year = {2005},
  doi = {10.1103/PhysRevD.72.054026}, eprint = {hep-ph/0505002}}

@article{Lucha:1991vn,
  author = {Lucha, W. and Sch\"oberl, F. F. and Gromes, D.},
  title = {Bound states of quarks},
  journal = {Phys. Rep.}, volume = {200}, pages = {127}, year = {1991},
  doi = {10.1016/0370-1573(91)90001-3}}

@article{Ebert:2011jc,
  author = {Ebert, D. and Faustov, R. N. and Galkin, V. O.},
  title = {Spectroscopy and {R}egge trajectories of heavy quarkonia and {$B_c$} mesons},
  journal = {Eur. Phys. J. C}, volume = {71}, pages = {1825}, year = {2011},
  doi = {10.1140/epjc/s10052-011-1825-9}, eprint = {1111.0454}}

@article{Li:2009zu,
  author = {Li, B.-Q. and Chao, K.-T.},
  title = {Higher charmonia and {$X,Y,Z$} states with screened potential},
  journal = {Phys. Rev. D}, volume = {79}, pages = {094004}, year = {2009},
  doi = {10.1103/PhysRevD.79.094004}, eprint = {0903.5506}}

@article{Brambilla:2004jw,
  author = {Brambilla, N. and Pineda, A. and Soto, J. and Vairo, A.},
  title = {Effective field theories for heavy quarkonium},
  journal = {Rev. Mod. Phys.}, volume = {77}, pages = {1423}, year = {2005},
  doi = {10.1103/RevModPhys.77.1423}, eprint = {hep-ph/0410047}}

@article{Brambilla:2010cs,
  author = {Brambilla, N. and others},
  title = {Heavy quarkonium: progress, puzzles, and opportunities},
  journal = {Eur. Phys. J. C}, volume = {71}, pages = {1534}, year = {2011},
  doi = {10.1140/epjc/s10052-010-1534-9}, eprint = {1010.5827}}

@article{Bali:2000gf,
  author = {Bali, G. S.},
  title = {{QCD} forces and heavy quark bound states},
  journal = {Phys. Rep.}, volume = {343}, pages = {1}, year = {2001},
  doi = {10.1016/S0370-1573(00)00079-X}, eprint = {hep-ph/0001312}}

@article{Asmussen:2025,
  author = {Asmussen, T. M. B. and H\"ollwieser, R. and Knechtli, F. and Korzec, T.},
  title = {The determination of potential scales in 2+1 flavor {QCD}},
  journal = {Eur. Phys. J. C}, volume = {85}, pages = {673}, year = {2025},
  doi = {10.1140/epjc/s10052-025-14339-y}, eprint = {2412.10215}}

@article{Richardson:1978bt,
  author = {Richardson, J. L.},
  title = {The heavy quark potential and the {$\Upsilon$}, {$J/\psi$} systems},
  journal = {Phys. Lett. B}, volume = {82}, pages = {272}, year = {1979},
  doi = {10.1016/0370-2693(79)90753-6}}

@article{Eichten:1995ch,
  author = {Eichten, E. J. and Quigg, C.},
  title = {Quarkonium wave functions at the origin},
  journal = {Phys. Rev. D}, volume = {52}, pages = {1726}, year = {1995},
  doi = {10.1103/PhysRevD.52.1726}, eprint = {hep-ph/9503356}}

@article{VanRoyen:1967nq,
  author = {Van Royen, R. and Weisskopf, V. F.},
  title = {Hadron decay processes and the quark model},
  journal = {Nuovo Cim. A}, volume = {50}, pages = {617}, year = {1967},
  doi = {10.1007/BF02823542}}

@article{Feynman:1939zza,
  author = {Feynman, R. P.},
  title = {Forces in molecules},
  journal = {Phys. Rev.}, volume = {56}, pages = {340}, year = {1939},
  doi = {10.1103/PhysRev.56.340}}

@article{Assi:2026,
  author = {Assi, B. and Kronfeld, A. S. and Vaiva, S. and Wagman, M. L.},
  title = {Renormalon subtracted nonrelativistic {QCD} for heavy hadron systems},
  journal = {arXiv e-prints}, year = {2026}, eprint = {2607.08817}, note = {arXiv:2607.08817 [hep-ph]}}

@article{PDG:2026,
  author = {Takahashi, F. and others},
  collaboration = {Particle Data Group},
  title = {Review of Particle Physics},
  journal = {Int. J. Mod. Phys. A}, volume = {41}, pages = {2630011}, year = {2026},
  doi = {10.1142/S0217751X26300115}}

@article{Mizuk:2012pb,
  author = {Mizuk, R. and others},
  collaboration = {Belle},
  title = {Evidence for the {$\eta_b(2S)$} and observation of {$h_b(1P)\to\eta_b(1S)\gamma$} and {$h_b(2P)\to\eta_b(1S)\gamma$}},
  journal = {Phys. Rev. Lett.}, volume = {109}, pages = {232002}, year = {2012},
  doi = {10.1103/PhysRevLett.109.232002}, eprint = {1205.6351}}

@article{Lagaris:1998,
  author = {Lagaris, I. E. and Likas, A. and Fotiadis, D. I.},
  title = {Artificial neural networks for solving ordinary and partial differential equations},
  journal = {IEEE Trans. Neural Netw.}, volume = {9}, pages = {987}, year = {1998},
  doi = {10.1109/72.712178}}

@article{Raissi:2019,
  author = {Raissi, M. and Perdikaris, P. and Karniadakis, G. E.},
  title = {Physics-informed neural networks: A deep learning framework for solving forward and inverse problems involving nonlinear partial differential equations},
  journal = {J. Comput. Phys.}, volume = {378}, pages = {686}, year = {2019},
  doi = {10.1016/j.jcp.2018.10.045}}

@inproceedings{Jin:2022,
  author = {Jin, H. and Mattheakis, M. and Protopapas, P.},
  title = {Physics-informed neural networks for quantum eigenvalue problems},
  booktitle = {2022 International Joint Conference on Neural Networks (IJCNN)},
  year = {2022}, eprint = {2203.00451}, note = {arXiv:2203.00451}}

@article{Mutuk:2019,
  author = {Mutuk, H.},
  title = {Cornell potential: A neural network approach},
  journal = {Adv. High Energy Phys.}, volume = {2019}, pages = {3105373}, year = {2019},
  doi = {10.1155/2019/3105373}, eprint = {1812.06802}}

@article{Mahmood:2024,
  author = {Mahmood, T. and Darwish, J. A. and Hussain, T. and Ahmed, M. and Sherwani, R. A. K.},
  title = {Solving {S}chr\"odinger wave equation for the charmonium spectrum using artificial neural networks},
  journal = {Adv. High Energy Phys.}, volume = {2024}, pages = {5195790}, year = {2024},
  doi = {10.1155/2024/5195790}}

@article{Mahmood:2026,
  author = {Mahmood, T. and Arshad, W. and Naseer, B. and Raya, A.},
  title = {Physics-informed classical and quantum neural networks for one-dimensional {S}chr\"odinger eigenvalue problems},
  journal = {arXiv e-prints}, year = {2026}, eprint = {2609.22189}, note = {arXiv:2609.22189}}

@article{Shi:2021qri,
  author = {Shi, S. and Zhou, K. and Zhao, J. and Mukherjee, S. and Zhuang, P.},
  title = {Heavy quark potential in the quark-gluon plasma: Deep neural network meets lattice quantum chromodynamics},
  journal = {Phys. Rev. D}, volume = {105}, pages = {014017}, year = {2022},
  doi = {10.1103/PhysRevD.105.014017}, eprint = {2105.07862}}

@article{Kou:2025,
  author = {Kou, W. and Lin, X. and Guo, B. and Chen, X.},
  title = {Physics-informed neural network approach to quark-antiquark color flux tube},
  journal = {Phys. Rev. D}, volume = {112}, pages = {056027}, year = {2025},
  doi = {10.1103/z61n-r7gw}, eprint = {2506.03513}}

@article{Zhang:2026,
  author = {Zhang, Y. and Chen, X. and Martin Contreras, M. A.},
  title = {Heavy quarkonium spectrum and decay constants from a neural-network-based holographic model},
  journal = {arXiv e-prints}, year = {2026}, eprint = {2601.18133}, note = {arXiv:2601.18133}}

@article{Mitarai:2018,
  author = {Mitarai, K. and Negoro, M. and Kitagawa, M. and Fujii, K.},
  title = {Quantum circuit learning},
  journal = {Phys. Rev. A}, volume = {98}, pages = {032309}, year = {2018},
  doi = {10.1103/PhysRevA.98.032309}, eprint = {1803.00745}}

@article{PerezSalinas:2020,
  author = {P\'erez-Salinas, A. and Cervera-Lierta, A. and Gil-Fuster, E. and Latorre, J. I.},
  title = {Data re-uploading for a universal quantum classifier},
  journal = {Quantum}, volume = {4}, pages = {226}, year = {2020},
  doi = {10.22331/q-2020-02-06-226}, eprint = {1907.02085}}

@article{Schuld:2021,
  author = {Schuld, M. and Sweke, R. and Meyer, J. J.},
  title = {Effect of data encoding on the expressive power of variational quantum-machine-learning models},
  journal = {Phys. Rev. A}, volume = {103}, pages = {032430}, year = {2021},
  doi = {10.1103/PhysRevA.103.032430}, eprint = {2008.08605}}

@article{Kyriienko:2021,
  author = {Kyriienko, O. and Paine, A. E. and Elfving, V. E.},
  title = {Solving nonlinear differential equations with differentiable quantum circuits},
  journal = {Phys. Rev. A}, volume = {103}, pages = {052416}, year = {2021},
  doi = {10.1103/PhysRevA.103.052416}, eprint = {2011.10395}}

@article{Kingma:2014,
  author = {Kingma, D. P. and Ba, J.},
  title = {Adam: A method for stochastic optimization},
  journal = {arXiv e-prints}, year = {2014}, eprint = {1412.6980}, note = {arXiv:1412.6980}}

@article{Fadin:1987wz,
  author = {Fadin, V. S. and Khoze, V. A.},
  title = {Threshold behavior of heavy top production in $e^+e^-$ collisions},
  journal = {JETP Lett.}, volume = {46}, pages = {525}, year = {1987}}

@article{Hagiwara:2008df,
  author = {Hagiwara, K. and Sumino, Y. and Yokoya, H.},
  title = {Bound-state effects on top quark production at hadron colliders},
  journal = {Phys. Lett. B}, volume = {666}, pages = {71}, year = {2008},
  doi = {10.1016/j.physletb.2008.07.006}, eprint = {0804.1014}}

@article{Kiyo:2008bv,
  author = {Kiyo, Y. and K\"uhn, J. H. and Moch, S. and Steinhauser, M. and Uwer, P.},
  title = {Top-quark pair production near threshold at {LHC}},
  journal = {Eur. Phys. J. C}, volume = {60}, pages = {375}, year = {2009},
  doi = {10.1140/epjc/s10052-009-0892-7}, eprint = {0812.0919}}

@article{Fuks:2021xje,
  author = {Fuks, B. and Hagiwara, K. and Ma, K. and Zheng, Y.-J.},
  title = {Signatures of toponium formation in {LHC} run 2 data},
  journal = {Phys. Rev. D}, volume = {104}, pages = {034023}, year = {2021},
  doi = {10.1103/PhysRevD.104.034023}, eprint = {2102.11281}}

@article{Fuks:2024yjj,
  author = {Fuks, B. and Hagiwara, K. and Ma, K. and Zheng, Y.-J.},
  title = {Simulating toponium formation signals at the {LHC}},
  journal = {Eur. Phys. J. C}, volume = {85}, pages = {157}, year = {2025},
  doi = {10.1140/epjc/s10052-025-13853-3}, eprint = {2411.18962}}

@article{Sjostrand:2026,
  author = {Sj\"ostrand, T. and Khoze, V. A. and Preuss, C. T.},
  title = {Top pair threshold revisited},
  journal = {Eur. Phys. J. C}, volume = {86}, pages = {1145}, year = {2026},
  doi = {10.1140/epjc/s10052-026-16444-y}, eprint = {2605.19546}}

@article{CMS:2025kzt,
  collaboration = {CMS},
  author = {{CMS Collaboration}},
  title = {Observation of a pseudoscalar excess at the top quark pair production threshold},
  journal = {Rep. Prog. Phys.}, volume = {88}, pages = {087801}, year = {2025},
  doi = {10.1088/1361-6633/adf7d3}, eprint = {2503.22382}}

@article{CMS:2026lj,
  collaboration = {CMS},
  author = {{CMS Collaboration}},
  title = {Observation of an excess at the top quark pair production threshold in the single-lepton channel},
  journal = {arXiv e-prints}, year = {2026}, eprint = {2608.19546},
  note = {arXiv:2608.19546}}

@article{ATLAS:2026,
  collaboration = {ATLAS},
  author = {{ATLAS Collaboration}},
  title = {Observation of a cross-section enhancement near the $t\bar{t}$ production threshold in $\sqrt{s}=13$ {TeV} $pp$ collisions with the {ATLAS} detector},
  journal = {Rep. Prog. Phys.}, volume = {89}, pages = {057801}, year = {2026},
  doi = {10.1088/1361-6633/ae60a0}, eprint = {2601.11780}}

@article{Dobbs:2012zn,
  author = {Dobbs, S. and Metreveli, Z. and Seth, K. K. and Tomaradze, A. and Xiao, T.},
  title = {Observation of {$\eta_b(2S)$} in {$\Upsilon(2S)\to\gamma\eta_b(2S)$}, {$\eta_b(2S)\to$} hadrons, and confirmation of {$\eta_b(1S)$}},
  journal = {Phys. Rev. Lett.}, volume = {109}, pages = {082001}, year = {2012},
  doi = {10.1103/PhysRevLett.109.082001}, eprint = {1204.4205}}

\end{document}